\documentclass[a4paper,USenglish,cleveref,autoref]{lipics-v2021}
\hideLIPIcs
\makeatletter
\providecommand{\@ArticleNo}{}
\makeatother

\usepackage{amsmath}
\usepackage{amssymb}
\usepackage{mathtools}
\usepackage{graphicx}
\usepackage{xspace}
\usepackage{xcolor}
\usepackage{multirow}
\usepackage{booktabs}
\usepackage{tabularx}
\usepackage{array}
\usepackage[linesnumbered,ruled,vlined]{algorithm2e}
\usepackage{makecell} \usepackage{tabularray}
\UseTblrLibrary{booktabs}

\title{Towards Socially Optimal Distributed Leader Election and Team Formation}

\author{Amitabh Trehan}{Durham University, United Kingdom}{amitabh.trehan@durham.ac.uk}{https://orcid.org/0000-0002-2998-0933}{}\author{Chhaya Trehan}{Reykjavík University, Iceland}{chhaya.dhingra@gmail.com}{https://orcid.org/0000-0002-3249-3212}{}\author{Nithin Salevemula}{Department of Computer Science and Engineering, IIT Madras, Chennai, India}{nithinprakash9999@gmail.com}{https://orcid.org/0009-0005-6921-7720}{}

\author{Shreyas Pai}{Department of Computer Science and Engineering, IIT Madras, Chennai, India}{shreyas@cse.iitm.ac.in}{https://orcid.org/0000-0003-2409-7807}{}

\authorrunning{A. Trehan, C. Trehan, N. Salevemula, and S. Pai}
\Copyright{Amitabh Trehan, Chhaya Trehan, Nithin Salevemula, and Shreyas Pai}


\nolinenumbers
\begin{document}
\maketitle
\begin{abstract}
Leader election is among the most fundamental and extensively studied problems in distributed computing. A leader election algorithm terminates with exactly one node in the network being elected as a leader.
In the classic setting, nodes are `well behaved', diligently following the stated protocol, indifferent to which node is elected as the leader, with the primary objective being to minimize measures such as message and round complexity
~[Kutten et al. J.ACM 2016].
In rational distributed computing, network nodes are modeled as rational(selfish) agents with preferences over the outcomes of the computation. Consequently, a node may deviate from the prescribed algorithm if doing so results in a more preferred outcome. For example, a node may prefer to be a leader or maybe not. Thus, the algorithm must not only elect a leader correctly when all nodes follow the protocol, but also ensure that no node can profit by deviating from it.~[Abraham et al, ACM TEC 2019].

This work applies game theory to distributed computing, studying leader election in a rational distributed setting under the \textsc{Congested Clique} model. The network has $n$ nodes with every pair of nodes able to communicate directly but using only $O(\log n)$-bits messages. 
We further augment the rational congested clique model by permitting optional monetary transfers between nodes. 
Each node has a private valuation that represents the benefit it receives from being elected leader. The nodes may deviate from the prescribed protocol in an attempt to maximize their utility. We seek to design socially optimal mechanisms that maximize the sum of the nodes' utilities. Because monetary transfers occur only among nodes in the network, they do not affect aggregate utility. Thus, maximizing social welfare is equivalent to electing the node with the highest valuation. We present an algorithm that elects the highest-valued node with probability $1-1/n$ and the second-highest-valued node with probability $1/n$.

In addition, we generalize leader election to the problem of \emph{team formation}: electing a team of fixed constant size $L>1$ instead of a single individual. Each player has a private valuation to be in a selected team. We seek mechanisms that select a team with the highest total valuation (sum of members' individual valuations).
We also consider the same problem 
with a threshold constraint: the selected team must have a total valuation of at least $T$ for its members to receive their utilities.
For both versions,
we design two protocols: a \emph{uniform random selection protocol}, which selects a feasible team uniformly at random, and a \emph{Green--Laffont (GL)}-inspired protocol, which uses valuation-dependent selection and payments to improve social welfare. For the team formation game without a threshold constraint, we prove that the GL-inspired mechanism performs at least as well as the uniform random selection protocol. For the threshold-constrained team formation game, we provide a counterexample showing that the GL-inspired mechanism can perform worse than the uniform random selection protocol.

\end{abstract}

\section{Introduction}
\label{sec:intro}

Distributed computing is concerned with solving problems over a network of multiple agents (nodes). This forms the foundation of modern networks in all its forms ranging from the Internet, cryptocurrency, big data processing, to social networks. The algorithms are generally designed assuming that nodes follow their designated protocol, which may include catering to failure scenarios such as crash failures, Byzantine behavior etc. What if the network consists of independent agents coming together in a network for their own benefit and motivations? Will the nodes follow the intended protocols? For example, such networks could be peer-to-peer networks, Internet Autonomous Systems (AS), or social networks. This is where insights from Game Theory can be brought to bear towards distributed algorithm design and network formation~\cite{AbrahamDH2019,EUgrant}. We may call this setting \emph{rational distributed computing} or distributed computing with rational agents~\cite{AbrahamDH2019,HalpernTeague-STOC04,HalpernXavier-PODC16}. 

Leader election is one of the earliest problems studied distributed computing~\cite{LeLann-DistSystems1977} and one of its most foundational ones. It is a symmetry-breaking problem that serves as a building block for many distributed algorithms. In the classic setting, nodes follow the algorithm without any deviations, being indifferent to who the eventual leader is. Thus, the primary objectives are to minimize measures such as time (round complexity) and message complexity (total messages exchanged)~\cite{KuttenPPT-JACM-15,KuttenLocal,Kutten}.

In our setting, nodes have preferences over computational outcomes and may deviate from the prescribed protocol when doing so increases their utility. For example, a node may prefer to be elected leader or may assign a quantifiable value to taking on this role. Consequently, classical algorithms may not work as intended because they typically assume that nodes follow the prescribed protocol. For example, many such algorithms require nodes to generate random values locally according to a specified distribution. In a rational setting, however, nodes control their own random choices and may alter them when doing so benefits them. If an algorithm instructs a node to become active or propose itself as a leader with probability \(p<1\), a node that benefits from leadership may instead choose to do so with probability \(1\).

Thus, the objective of a leader election protocol in a rational setting is to guaranty a valid leader election while accounting for the strategic behavior of participating nodes. In particular, the protocol should ensure that no node has an incentive to deviate from the prescribed algorithm, which requires the algorithm to induce an appropriate equilibrium among the participating nodes.

Beyond ensuring rationality resilience and the validity of the outcome, different design objectives can naturally arise in this setting. One may additionally seek fairness, which can be achieved by ensuring that every node has an equal probability of being elected. Abraham et al.~\cite{AbrahamDH2019} study this objective and provide a fair leader-election protocol for the clique network with an ex post Nash equilibrium. Another objective arises when nodes have private valuations for becoming the leader: selecting the leader that maximizes the network's social welfare, defined as the sum of all players’ payoffs. The algorithm in \cite{AbrahamDH2019} achieves the expected social welfare equal to the average valuation of the participating nodes. This raises a natural question: can we do better? In this paper, we investigate whether monetary transfers can improve expected social welfare, as they do in the mechanism-design literature. However, standard mechanism-design settings often assume an auctioneer or another third party to collect payments or provide subsidies. A distributed network has no such intermediary, so transfers must take place exclusively among the agents. Accordingly, we study leader election in the Congested Clique model in this setting. Each node has a private valuation for being elected leader, and we allow monetary transfers among the nodes in addition to message exchange. We investigate the design of distributed mechanisms that account for both social welfare, defined as the sum of all players’ payoffs, and the strategic behavior of rational nodes.

We then generalize leader election to the \emph{team formation} problem, where a fixed constant number \(L\) of nodes are selected instead of a single leader. A selected node receives utility based on its private valuation, and the objective is to select a team that maximizes social welfare while maintaining appropriate incentive properties. Finally, we introduce a threshold constraint into the team formation problem. In this setting, a node receives utility from being selected only when the total valuation of the selected team is at least a given threshold \(T\). We study this threshold-constrained team formation problem as a distributed mechanism-design problem and investigate how the threshold constraint affects the incentive properties and social welfare of the resulting mechanisms.

To the best of our knowledge, we are the first to study social-welfare-maximizing leader election and team formation in a distributed network of rational agents where no external monetary transfers are allowed. That is the only permissible monetary transfers are those between agents in the network. Such transfers allow us to design auction-based mechanisms, which can substantially improve social welfare compared to protocols without payments. To achieve this, we build on the Green–Laffont (GL) mechanism~\cite{GreenLaffont1979}, a dominant-strategy incentive-compatible (DSIC) auction mechanism that is balanced, i.e. the sum of payments across all agents is zero. In the GL mechanism, the designer selects one player $p^*$, ignores the valuation of that player, and conducts a second-price auction among the remaining players. The winner’s payment is transferred to the selected player $p^*$. 

The GL mechanism is centralized, it assumes the existence of a trusted third party to select the player $p^*$, collect payments from players participating in the auction, and transfer them to $p^*$. In a distributed setting, no trusted third party is available to perform these tasks. To emulate the GL mechanism, we select a player using the distributed fair leader-election protocol of Abraham et al.~\cite{AbrahamDH2019}. 
Therefore, in the distributed case, the player $p^*$ is chosen uniformly at random from the set of players. Then we ask $p^*$ to act as the auctioneer and conduct a second-price auction among the remaining players. Specifically, every player except the auctioneer broadcasts their valuation. The player with the highest valuation is elected and must pay the second-highest valuation among the players other than the auctioneer. To ensure that the payment is made, the auctioneer agrees on the elected leader only after receiving the required payment. We prove that this modification to the GL mechanism constitutes an ex-post Nash equilibrium.

We apply similar techniques to team formation. First, we select the player $p^*$ using the distributed fair leader-election protocol of Abraham et al.~\cite{AbrahamDH2019}. Then $p^*$ acts as the auctioneer and conducts a VCG auction~\cite{vickrey1961,clarke1971,groves1973} to allocate the team slots among the remaining players. Specifically, every player except $p^*$ broadcasts their valuation. If the team has \(L\) slots, the \(L\) players with the highest valuations, excluding $p^*$, are selected. Each selected players are asked to pay the \((L+1)\)-th-highest valuation among the players. excluding $p^*$.
However, when team formation is subject to a threshold, we cannot always select an auctioneer uniformly at random and exclude that player from the team, since some agents may be essential to meeting the threshold. We adapt the mechanism as follows. After all players except the auctioneer broadcast their valuations, the players determine whether the best team that excludes the auctioneer meets the threshold. If it does, the remaining steps are the same as in the threshold-free team formation mechanism. There are also protocols that select a team uniformly at random when there is no threshold, and uniformly at random from all teams whose total valuation meets the threshold when a threshold is imposed. For both leader election and team formation, we prove that, for every valuation profile, the GL mechanism achieves expected social welfare at least as high as the corresponding uniform-random protocol in leader election and threshold-free team formation. Surprisingly, this guarantee does not extend to threshold-constrained team formation: depending on the valuation profile, threshold, and team size either the GL mechanism or the uniform-random protocol may achieve higher expected social welfare. We present the mechanisms and analyze their welfare properties in detail in the respective sections.

\subsection{Model}
\label{sec:model}

We work in the synchronous Congested Clique model~\cite{congestClique}. The communication network is represented by an undirected graph \(G=(N,E)\), where \(N\) is the set of rational agents (nodes), each with a unique identifier, and
\(
E=\bigl\{\{i,j\}: i,j\in N,\ i\neq j\bigr\}
\)
is the set of all possible communication links between pairs of agents. Thus, \(G\) is a clique, and every pair of agents can communicate directly. A protocol proceeds in synchronous communication \emph{rounds}. In each round, an agent performs local computation, sends a \(O(\log n)\)-bit message to every other agent, and receives the messages sent to it in the previous round, where \(n=|N|\). We treat messages as non-binding communication: agents are not required to commit to a message and may send conflicting messages in later rounds. Thus, communication captures cheap talk~\cite{cheaptalk} subject to the Congested Clique’s per-round message-size and timing constraints.

We extend the standard Congested Clique model by allowing agents to make monetary transfers to one another over their communication links in each round. These transfers are separate from the messages. There is no external auctioneer or trusted third party to enforce payments; an agent can verify whether a transfer to itself has been made and respond to deviations according to the protocol.

In addition to a unique identifier, each agent \(i\in N\) has a private valuation \(v_i\in\mathbb{R}_{\geq 0}\)(assumed to have an \(O(\log n)\)-bit representation). In the leader-election setting, \(v_i\) represents the utility that agent \(i\) derives from being elected as the leader. In the team-formation setting, it represents the utility that agent \(i\) derives from being selected as a member of the team. The valuation \(v_i\) is private information known only to agent \(i\). We assume that no communication occurs among the agents before the execution of the protocol.

\medskip \noindent
\textbf{Output Labels:}
At the end of the protocol, every agent irrevocably outputs one of the values in \(\{0,1,\bot\}\). In the leader-election setting, output \(1\) indicates that the agent declares itself to be the leader, while output \(0\) indicates that it declares itself not to be the leader. In the team-formation setting, output \(1\) indicates that the agent declares itself to be a member of the team, while output \(0\) indicates that it declares itself not to be a member of the team. In both settings, \(\bot\) denotes that the agent aborts.

A leader-election outcome is \emph{valid} if and only if exactly one agent outputs \(1\) and every other agent outputs \(0\). An outcome is \emph{invalid} if all agents output \(0\), more than one agent outputs \(1\), or at least one agent outputs \(  \bot\).

A team-formation outcome is \emph{valid} if and only if exactly \(L\) agents output \(1\) and every other agent outputs \(0\). An outcome is \emph{invalid} if the number of agents outputting \(1\) is different from \(L\), or if at least one agent outputs \(\bot\).

\medskip\noindent
\textbf{Utility Function:}
Since the agents are rational, they may have preferences over the possible outcomes of the protocol. These preferences are represented by a utility function that specifies the payoff received by each agent for every possible outcome. We define the utility functions separately for each problem and describe them in detail when introducing the corresponding problem. 
\subsection{Preliminaries and Definitions}
\label{sec:prelim}

Let \(G=(N,E)\) be the communication network and let
\(N_i=\{j\in N:\{i,j\}\in E\}\) denote the neighborhood of agent \(i\).
\begin{definition}[Labels and Outcomes]
Let \(\mathcal{L}\) be the set of labels that an agent may output. An
\emph{outcome} is an \(n\)-tuple \(\mathbf{x}=(x_1,\ldots,x_n)\), where
\(x_i\in\mathcal{L}\) is the label output by agent \(i\). We denote the set
of all possible outcomes by \(X=\mathcal{L}^n\).
\end{definition}

\begin{definition}[Distributed Mechanism]
A \emph{distributed mechanism} \(\mathcal{M}\) is a protocol executed by the
agents in \(R\) synchronous rounds. In each round \(r\in[R]\), for every
agent \(i\in N\), the mechanism specifies:
(i) the message \(m_{ij}^r\) that \(i\) sends to every
\(j\in N_i\);
(ii) the amount \(p_{ij}^r\) that \(i\) pays to every \(j\in N_i\); and
(iii) the amount \(p_{ji}^r\) that \(i\) receives from every
\(j\in N_i\). These actions may depend on the agent's private valuation,
local state, and the information received in previous rounds.  At the end of its execution, each agent \(i\in N\) outputs a label
\(x_i\in\mathcal{L}\) and terminates. The vector
\(\mathbf{x}=(x_1,\ldots,x_n)\in X\) is called the \emph{outcome} of the mechanism.
The mechanism terminates when all agents have terminated.
\end{definition}

\begin{definition}[Final Payoff]
Let \(\mathbf{x}\) be the outcome produced by the mechanism. For an agent
\(i\in N\), let \(v_i(\mathbf{x})\) denote its valuation for the outcome \(\mathbf{x}\).
The \emph{final payoff} of agent \(i\) is
\[
u_i(\mathbf{x})=v_i(\mathbf{x})+\sum_{r=1}^{R}\sum_{j\neq i}p_{ji}^r
-\sum_{r=1}^{R}\sum_{j\neq i}p_{ij}^r.
\]
Thus, the final payoff consists of the value obtained from the outcome,
plus the total amount received from other agents, minus the total amount
paid to other agents.
\end{definition}

\begin{definition}[Social Welfare]
The \emph{social welfare} of an outcome \(\mathbf{x}\) is the sum of the final payoffs of all agents,
\(
W=\sum_{i\in N}u_i(\mathbf{x}).
\)
\end{definition}
\begin{definition}[Optimal Social Welfare]
The \emph{optimal social welfare} is the maximum social welfare over all outcomes. That is,
\(
W^*=\max_{\mathbf{x}} W(\mathbf{x})
\).
\end{definition}

\begin{definition}[Nash equilibrium]
A Nash equilibrium in mixed strategies of an extensive game is
a profile \(\sigma^*=(\sigma^*_i)_{i\in N}\) of mixed strategies with the property that for every 
node \(i \in N\) we have \(
\mathbb{E}\!\left[u_i(\sigma_i^*,\sigma^*_{-i})\right]
\geq
\mathbb{E}\!\left[u_i(\sigma_i,\sigma^*_{-i})\right]
\) where
\(
\sigma_{-i}^*=(\sigma_j^*)_{j\in N\setminus\{i\}}
\)
denotes the equilibrium strategies of all agents other than \(i\). That is, no agent can increase its expected utility by unilaterally
deviating from its prescribed strategy, while the strategies of all
other agents remain fixed.
\end{definition}
\begin{definition}[Ex-post Nash equilibrium]\label{expost}
A strategy profile \(\sigma^*=(\sigma_i^*)_{i\in N}\) is an ex-post Nash equilibrium if, for every agent \(i\in N\), every type profile \(\theta\), and every alternative strategy \(\sigma_i\), we have
\(
E[u_i(\sigma_i^*(\theta_i),\sigma_{-i}^*(\theta_{-i});\theta)]
\geq
E[u_i(\sigma_i(\theta_i),\sigma_{-i}^*(\theta_{-i});\theta)].
\)
That is, for every realized type profile, no agent can increase its utility by unilaterally deviating from its prescribed strategy, assuming all other agents follow their prescribed strategies.
\end{definition}

\begin{definition}[Dominant-Strategy Incentive Compatibility]
Let $\sigma_i^\ast(v_i)$ denote the strategy prescribed to agent $i$
when its true valuation is $v_i$. A distributed mechanism is
\emph{dominant-strategy incentive compatible} (DSIC) if, for every
agent $i\in N$, every valuation profile
$\mathbf{v}=(v_i,\mathbf{v}_{-i})$, every alternative strategy
$\widehat{\sigma}_i$ available to agent $i$, and every strategy profile
$\tau_{-i}$ of the other agents,
\[
\mathbb{E}\!\left[
u_i\bigl(\mathbf{v};
\sigma_i^\ast(v_i),\tau_{-i}\bigr)
\right]
\geq
\mathbb{E}\!\left[
u_i\bigl(\mathbf{v};
\widehat{\sigma}_i,\tau_{-i}\bigr)
\right].
\]
The expectation is over any randomization used by the mechanism or
the agents' strategies.
\end{definition}

\noindent
\textbf{Tie-breaking convention:} Throughout the paper, whenever two or more players have equal reported valuations, ties are broken deterministically according to player IDs: the player with the smaller ID is preferred. This convention is used consistently in all algorithms and mechanisms.

\subsection{Related Work}
\label{sec:related_work}
\textbf{Leader Election in Distributed Computing:}
Leader election is a fundamental and extensively studied problem in
distributed computing, with a rich body of work in the
\textsc{Congested Clique} model \cite{1,2,3,4,Kutten,KuttenLocal}. In the
classical setting, nodes are assumed to faithfully follow the prescribed
algorithm, and the primary objectives are typically to minimize message
and round complexity. In contrast, in our setting, nodes are rational
and may deviate from the prescribed protocol when doing so improves
their utility.
Leader election has also been studied in distributed networks of
rational agents~\cite{AfekGFS13,AbrahamDH2019}. Abraham et al.~\cite{AbrahamDH2019} study leader
election in networks of rational agents in both clique and chain
networks. Their model allows agents to have arbitrary preferences over the agents being elected leader, while assuming that every agent strictly prefers any valid leader election to an invalid outcome. We use their leader-election protocol
for the clique as a component of our mechanism. 

\medskip\noindent
\textbf{Mechanism Design and Budget-Balanced Auctions:}
Leader election can naturally be viewed as an auction for a unique
leadership position, where each agent has a private valuation for being
selected as the leader. This perspective connects distributed leader
election to mechanism design and auction theory. In particular, when
monetary transfers are restricted to take place among the participating
agents, the setting is naturally related to budget-balanced single-item
auctions.
The Green--Laffont impossibility theorem shows that, in general
quasi-linear environments, no social choice mechanism can simultaneously
satisfy dominant-strategy incentive compatibility, budget balance, and
social efficiency \cite{GreenLaffont1979}. This impossibility motivates
the study of mechanisms that trade off efficiency against budget
balance and incentive properties.
Building on this line of work, Nath and Sandholm~\cite{Swaprava} study the
trade-off between efficiency and budget balance in general quasi-linear
domains with bounded valuations. They consider strategyproof and
budget-balanced social choice mechanisms that aim to achieve
approximate efficiency. For deterministic mechanisms, they show that
any strategyproof and budget-balanced mechanism must contain a
\emph{sink agent}: an agent whose valuation is ignored in determining
the outcome, while the payments collected from the other agents are
transferred to the sink. They further study randomized mechanisms using
\emph{generalized sink mechanisms}, in which the sink agent is selected
according to a distribution that may depend on the reported valuation
profile. Their results show that randomization can improve efficiency
while preserving strategyproofness and budget balance.

Mishra and Sharma~\cite{DBLP:journals/scw/MishraS18} study
budget-balanced auctions in which the item is allocated to the
highest-valued agent when it is allocated. Their mechanisms may,
however, leave the item unallocated with positive probability. This
probability can be interpreted as a \emph{burning probability}. Long et al.~\cite{alg2} study balanced ranking mechanisms, which distribute allocation probability among the highest-ranked agents while maximizing the probability assigned to the highest-valued agent within the class of ranking mechanisms. However, a higher probability of allocating the item to the highest-valued agent does not guarantee higher expected social welfare than under the GL mechanism for every valuation distribution. Faltings~\cite{alg4} considers social choice over a constrained outcome space, where feasible outcomes are defined by a constraint satisfaction problem. The paper proposes a mechanism that achieves ex-post incentive compatibility, individual rationality, and budget balance by sacrificing Pareto efficiency. The mechanism is also evaluated experimentally on randomly generated constraint optimization and resource allocation problems, demonstrating the trade-off between efficiency and budget balance.

More broadly,
Collet et al.~\cite{Collet} study LCL problems that can be solved by
greedy sequential algorithms, including MIS, \((\Delta+1)\)-coloring,
and maximal matching. They show that these problems admit distributed
algorithms that are robust to selfish behavior and whose prescribed
strategies form trembling-hand perfect equilibria. Nisan~\cite{Nisan99} presents a distributed mechanism for computing a truthful maximum independent set in chain networks. Hirvonen and Ranjbaran~\cite{distributed_mechanism_design} later study local distributed mechanisms, including a \(\Delta\)-approximation for the maximum-weight independent set problem. In both works, allocation and payment decisions are computed locally, but payments are made to third parties to enforce truthfulness. Our work instead focuses on mechanisms that use transfers among the agents themselves. Salevemula and Pai~\cite{rationalmis} study the maximal independent set (MIS) problem in networks of rational agents and develop algorithms that are resilient to rational deviations. Our equilibrium analysis follows a similar approach, particularly in distinguishing detectable from undetectable deviations and showing that no agent can improve its utility through a unilateral deviation.We use these arguments as a basis for establishing that our prescribed strategies constitute Nash equilibria. Our work differs from this line of research by viewing leader election as a mechanism design problem in which agents have private valuations for obtaining the
leadership position and monetary transfers are allowed between
neighboring agents. However, our focus is not on the flow of money and finance as in the realm of financial networks~\cite{BertschingerHS-FlowAllocGames-MathOR-2024,FriedetzkyKMST-IntervalDebtModel-TCS25,PappWattenhofer-NetworkFinance-ICALP2020}

\medskip\noindent
\textbf{Team Formation:}
We further generalize leader election to \emph{team formation}, where
exactly $L$ agents are selected instead of a single leader. Team
formation has also been studied from a mechanism-design perspective.
For example, \cite{EUgrant} considers team formation with a threshold
constraint, where the objective is to form a team whose total valuation
is at least a given threshold while optimizing the quality of the selected
team. Their setting does not impose a fixed team size and does not
consider distributed implementation.
In contrast, we study team formation in a distributed setting with a fixed team size \(L\). We consider two variants of the problem: a threshold-constrained variant, in which the selected team must have a total valuation of at least \(T\), and an unconstrained variant, in which no such requirement is imposed. For each setting, we design both a
uniform random selection protocol and a Green--Laffont-inspired
protocol, and study their incentive properties and social welfare.
 
\subsection{Our Results and Paper Organization}
\label{sec:our_contributions}

We first study \emph{leader election} among rational nodes with private valuations for becoming the leader. We consider two protocols. For completeness, we include the fair leader-election algorithm of Abraham et al.~\cite{AbrahamDH2019} in Algorithm~\ref{alg:fair_leader_election}, which selects the leader uniformly at random and achieves the average social welfare. We then present Algorithm~\ref{alg:leader_election_gl}, a distributed implementation of the Green--Laffont mechanism that uses agents' valuations and monetary transfers to improve social welfare.

We prove that, when all nodes follow the prescribed protocols, both algorithms terminate with a valid leader election, and the prescribed strategy profile constitutes an ex-post Nash equilibrium under the utility function defined in Equation~(\ref{eq:le_utility_function}). Furthermore, we show that the GL-inspired protocol achieves expected social welfare at least as high as that of the uniform random leader-election protocol. In particular, it selects the highest-valued leader with probability \(1-\frac{1}{n}\) and the second-highest-valued leader with probability \(\frac{1}{n}\). These results are established in Theorems~\ref{thm:fair_leader_election} and \ref{thm:GL_leader_election}.

We then generalize leader election to \emph{team formation}, where exactly
$L$ nodes are selected, and each selected node receives its private
valuation as its utility when selected. We design two protocols: the first,
Algorithm~\ref{alg:rand_team}, selects a team of size $L$ uniformly at
random, while the second, Algorithm~\ref{alg:GL-team-formation}, is
inspired by the Green--Laffont mechanism and uses valuation-dependent
selection and payments. We prove that, when all nodes follow the
prescribed protocols, both algorithms terminate with a valid team
formation and induce an ex-post Nash equilibrium and ex-post individually rational under the utility function in
Equation~(\ref{eq:utility_function_team}). Furthermore, we show that the
GL-inspired protocol achieves expected social welfare at least as high as
that of the uniform random selection protocol. These results are
established in Theorems~\ref{thm:fair_team_formation} and
\ref{thm:team_formation_1}.

Finally, we extend the team formation game to \emph{threshold-constrained
team formation}, where a selected node receives its valuation as utility
only if the total valuation of the selected team is at least a given
threshold \(T\). We again design two protocols: the first,
Algorithm~\ref{alg:rand_t_team}, selects a team uniformly at random from
the set of teams whose total valuation is at least \(T\), while the
second, Algorithm~\ref{alg:team_formation_threshold_2}, is inspired by
the Green--Laffont mechanism and uses valuation-dependent selection and
payments. We prove that, when all nodes follow the prescribed protocols, both
algorithms terminate with a valid team of size $L$ whose total
valuation is at least $T$, provided that at least one such team exists,
and induce an ex-post Nash equilibrium and ex-post individually rational under the utility function in
Equation~(\ref{eq:utility_function_TTF}). Unlike the threshold-free team
formation setting, where the GL-inspired protocol achieves at least as high
expected social welfare as uniform random selection, we show that this
guarantee does not hold under a threshold constraint. In particular, we
provide a counterexample in which the GL-inspired protocol achieves lower
expected social welfare than uniform random selection.
\begin{table}[t]
\centering
\caption{Comparison of the proposed algorithms for Leader Election (LE), Team Formation (TF), and Threshold Team Formation (TTF) problems. All algorithms take $O(1)$ rounds and $O(n^2)$ messages. When calculating the social welfare, we assume \(v_1\geq v_2\geq\cdots\geq v_n\) to be the player valuations in non-increasing order.
For TTF, \(\mathcal{F}\) denotes the set of feasible teams satisfying the threshold constraint.($^\dagger$ while the welfare is near-optimal, it is not always better than the average).}
\label{tab:comparison}
\begin{tblr}{
  width = \columnwidth,
  colspec = {
    X[1.5, l, m]   c              X[4.9, c, m]   X[2.6, c, m]   X[2, c, m]   },
  colsep = 6pt,
row{1} = {font=\bfseries, m},
}
\toprule
Problem & Algorithm & Expected Social Welfare(ESW) & ESW Comparison & Monetary Transfers\\
\midrule
\SetCell[r=2]{l} LE 
  & Random (Alg~\ref{alg:fair_leader_election}) & {\scriptsize\(\frac{1}{n}\sum_{i=1}^n v_i\)} & Average & 0 \\
  & GL-inspired (Alg~\ref{alg:leader_election_gl}) & {\scriptsize\(\left(1-\frac{1}{n}\right)v_{1}
+\frac{1}{n}v_{2}
\)} & Near-optimal& $1$ \\
\midrule
\SetCell[r=2]{l} TF 
  & Random (Alg~\ref{alg:rand_team}) &{\scriptsize\(\frac{L}{n}\sum_{i=1}^{n} v_i\)} & Average & $0$\\
  & GL-inspired (Alg~\ref{alg:GL-team-formation}) & {\scriptsize\(\left(1-\frac{1}{n}\right)\sum_{i=1}^{L} v_{i}+\frac{L}{n}v_{L+1}\)} & Near-optimal & $L$\\
\midrule
\SetCell[r=2]{l} TTF 
  & Random (Alg~\ref{alg:rand_t_team}) & {\scriptsize\(\frac{1}{|\mathcal{F}|}\sum_{S\in\mathcal{F}}\sum_{j\in S}v_j\)} & Average over feasible teams & $0$\\
  & GL-inspired (Alg~\ref{alg:team_formation_threshold_2}) & {\scriptsize $\geq\left(1-\frac{1}{n}\right)
\sum_{i=1}^{L}v_i+\frac{L}{n}v_{L+1}$} & Near-optimal$^\dagger$ & $\le L$\\
\bottomrule
\end{tblr}
\end{table}

We summarize the main results of our work in Table~\ref{tab:comparison}. The table compares the proposed algorithms for all three problems in terms of social welfare, message complexity, round complexity, and monetary transfers.

\section{Algorithms for Leader Election}
\label{sec:leaderEletion}
We seek a leader-election protocol for a clique of rational players that selects a leader to maximize the players’ total social welfare, is an ex-post Nash equilibrium, is ex-post individually rational (IR), and always produces a valid outcome, under the following utility function.\newline\newline
\textbf{Utility Function:} The valuation of player $i$ for becoming the unique leader is $v_i>0$. In round $r$, let $p_{ij}^r$ denote the net monetary transfer from player $i$ to player $j$, where $p_{ij}^r>0$ means that $i$ pays $j$, and $p_{ij}^r<0$ means that $i$ receives money from $j$. For an outcome vector $\mathbf{x}=(x_1,\ldots,x_n)$, the utility of player $i$ is defined as
\begin{align}
u_i(\mathbf{x},\mathbf{p}) =
\begin{cases}
v_i-\displaystyle\sum_{r}\sum_{\substack{j\neq i\\(i,j)\in E}}p_{ij}^r
& \text{if } x_i=1,\ x_k=0,\ \forall k\neq i,\\[8pt]
-\displaystyle\sum_{r}\sum_{\substack{j\neq i\\(i,j)\in E}}p_{ij}^r
& \text{otherwise.}
\end{cases}
\label{eq:le_utility_function}
\end{align}

We begin with the protocol proposed by~\cite{AbrahamDH2019}, which selects a player uniformly at random (UAR) as leader. For completeness, we briefly describe the protocol below, adapted to the setting in which all players’ identities are common knowledge.
\begin{algorithm}[th]
\caption{Fair Leader Election (for player $i$)\label{alg:fair_leader_election}}
\textbf{Round 1:}\

Sample a random number $r_i$ uniformly at random from $\{0,1,\dots, n-1\}$\;

Send $r_i$ to all players\;

\vspace{2mm}

\textbf{Round 2:}\

Upon receiving $r_j$ from all players, compute
\(
R=\left(\sum_{j=1}^n r_j\right)\bmod n
\) and send \(R\) to all the players

\textbf{Round 3:}\

Let $i^*$ be the player whose ID is the $(R+1)$-th smallest ID\;
If $i=i^*$  output \(1\) else output \(0\)\;
\textbf{Deviation rule:}
In every round, each player checks whether the messages it receives are
consistent with the prescribed protocol. If a player detects any deviation,
such as a missing message, an invalid message, or inconsistent values of
\(R\), it immediately stops executing the protocol and outputs
\(\bot\).

\end{algorithm}

\begin{theorem}\label{thm:fair_leader_election}
When all players follow Algorithm~\ref{alg:fair_leader_election}, the
algorithm terminates with a valid leader election. Moreover, each player
is elected with probability \(1/n\), and hence the expected social welfare
is equal to the average valuation of all players. The prescribed strategy
profile constitutes an ex-post Nash equilibrium and is ex-post individually rational. The
algorithm has message complexity \(O(n^2)\), round complexity \(O(1)\), and
requires no monetary transfers.
\end{theorem}

\begin{proof}
We will prove all the properties in the theorem statement one at a time. We first assume that all players follow the algorithm and prove validity
and compute the expected social welfare. We then establish ex-post individual
rationality and finally show that the prescribed strategy profile
constitutes an ex-post Nash equilibrium.

\medskip\noindent
\textbf{Validity:} 

Since the algorithm consists of three rounds, it terminates after three
rounds. When all players follow the protocol, every player receives the
random value \(r_j\) sent by every player \(j\). Hence, every player
computes the same value
\(
R=\left(\sum_{j=1}^n r_j\right)\bmod n.
\)
Since all players know the identifiers of all players, the value \(R\)
uniquely determines the \((R+1)\)-th smallest identifier. Therefore,
exactly one player outputs \(1\), while every other player outputs \(0\).
Thus, the resulting outcome is a valid leader election.

\medskip\noindent
\textbf{Social Welfare:} We show that \(R\) is uniformly distributed over
\(\{0,1,\ldots,n-1\}\). Fix any player \(i\), and let
\(
S=\left(\sum_{j\neq i}r_j\right)\bmod n.
\)
For any \(a\in\{0,1,\ldots,n-1\}\),
$$
\Pr[R=a\mid S]
=\sum_{x=0}^{n-1}
\Pr[r_i=x]\Pr[(x+S)\bmod n=a\mid S]
=\sum_{x=0}^{n-1}
\frac{1}{n}\cdot\frac{1}{n}
=\frac{1}{n}.
$$

Since \(\Pr[R=a\mid S=s]=1/n\) for every
\(s\in\{0,1,\ldots,n-1\}\), by the law of total probability,

$$
\Pr[R=a]
=\sum_{s=0}^{n-1}
\Pr[R=a\mid S=s]\Pr[S=s]
=\sum_{s=0}^{n-1}
\frac{1}{n}\Pr[S=s]
=\frac{1}{n}.
$$

Thus,
\(
R\sim\operatorname{Unif}\{0,1,\ldots,n-1\}.
\)
Since each value of \(R\) corresponds to exactly one player, every player
is elected with probability \(1/n\). Therefore, letting \(v_i\) denote
the valuation of player \(i\), the expected social welfare is
\(
\mathbb{E}[W_\mathrm{rand}]
=\sum_{i=1}^n\frac{1}{n}v_i
=\frac{1}{n}\sum_{i=1}^n v_i,
\)
which is the average valuation of all players.

\medskip\noindent
\textbf{Ex-post Individual rationality:}
Ex-post individual rationality. There are no monetary transfers in the mechanism. A player who is not elected receives payoff \(0\), while an elected player \(i\) receives payoff \(v_i\). Since valuations are non-negative, every player receives a non-negative payoff for every valuation profile when the prescribed algorithm is followed. Therefore, the mechanism is ex-post individually rational.

\medskip\noindent
\textbf{Ex-post Nash equilibrium:}
We show that no player can increase its expected utility by unilaterally
deviating from Algorithm~\ref{alg:fair_leader_election}, assuming that all
other players follow the prescribed strategy. Consider an arbitrary player \(i\). We classify deviations into three types : deviations that are detected, deviations that are not
detected, and deviations in the final output.
\begin{itemize}
    \item {Case 1: (The deviation is detected)}
Suppose that player $i$ deviates in a way that is detected by at least one other player. For example, $i$ may fail to send the required random value, send a value outside the prescribed range ${0,\ldots,n-1}$, or send different values of $r_i$ to different players.

In particular, suppose that $i$ sends $r_i$ and $r_i'$ to two different players, where $r_i\neq r_i'$. Since all players use the received random values to compute \(R\), the two players receiving different values from $i$ will compute different values of $R$. In the next round when players send their computed value of $R$, the inconsistency is detected because the received values of $R$ do not agree. All these deviations are detected by at least one node, and that node outputs \(\bot\) as it follows the deviation rule. Hence, the
execution is aborted and, by the utility function in Equation~(\ref{eq:le_utility_function}), every player receives utility $0$ in the abort outcome $\bot$. In particular, player $i$ receives utility $0$. On the other hand, by following the prescribed protocol, player $i$ receives at least \(0\) utility. Hence, the detectable deviation cannot yield a higher utility than following the prescribed strategy and is therefore not a profitable deviation.

\item{Case 2: (The deviation is not detected)}: 
Suppose player \(i\) chooses its random value according to an
arbitrary distribution \(q\) over \(\{0,\ldots,n-1\}\), while sending the
same value to all players. Let
\(
S=\left(\sum_{j\neq i}r_j\right)\bmod n.
\)
Since all players other than \(i\) follow the prescribed strategy, \(S\)
is uniformly distributed over \(\{0,\ldots,n-1\}\). For any
\(a\in\{0,\ldots,n-1\}\),
$$
\Pr[R=a]
=\sum_{x=0}^{n-1}
\Pr[r_i=x]\Pr[(x+S)\bmod n=a]
=\sum_{x=0}^{n-1}
q(x)\frac{1}{n}
=\frac{1}{n}\sum_{x=0}^{n-1}q(x)
=\frac{1}{n}.
$$

Thus,
\(
R\sim\operatorname{Unif}\{0,\ldots,n-1\},
\)
even when player \(i\) does not choose its random value uniformly.
Consequently, player \(i\) is still elected with probability \(1/n\),
and hence this deviation does not increase its expected utility.

\item{Case 3: (Deviating in the final output)}
Finally, consider a deviation only in the final output. Suppose that
player \(i\) is not the player selected by \(R\). If \(i\) outputs \(1\),
then either two players output \(1\), or the player selected by \(R\) and
player \(i\) both claim to be the leader. The resulting outcome is
invalid, and hence player \(i\) cannot obtain a payoff greater than the
positive expected payoff obtained by following the prescribed strategy.

If \(i\) is the player selected by \(R\), following the prescribed
strategy already gives player \(i\) its valuation \(v_i\). Changing its
final output cannot increase this payoff.

\end{itemize}
So far, we have considered a player's first deviation. A player may, however, deviate multiple times across different rounds. Our analysis covers this possibility because, after any deviation, it shows that the player's expected utility cannot increase, regardless of the player's subsequent actions—including whether it follows the algorithm or deviates again. Thus, regardless of how many times a player deviates, as long as all other players follow the algorithm, no unilateral deviation yields a higher expected utility than following Algorithm~\ref{alg:fair_leader_election}. Hence, the prescribed strategy profile constitutes a Nash equilibrium.\newline\newline
Finally, each player sends one message to all the players in Round 1 and 2, resulting in
\(O(n^2)\) messages in total. The algorithm terminates after three
rounds, giving \(O(1)\) round complexity, and no monetary transfers are
made. This completes the proof.
\end{proof}

Under uniform leader election, the expected social welfare is the average valuation of the players. To improve upon this benchmark, for \(n\geq 3\) we simulate a Green–Laffont-inspired mechanism~\cite{GreenLaffont1979} in the distributed network as follows. First, we use the fair leader election protocol of~\cite{AbrahamDH2019} to select a player as the auctioneer in the network. The selected auctioneer then conducts a second-price auction among the remaining players and collects the payment from the winner. A detailed description of the protocol is given in Algorithm~\ref{alg:leader_election_gl}.

\begin{algorithm}[th]
\caption{ GL-inspired mechanism (for player $i$)\label{alg:leader_election_gl}}

\textbf{Round 1:}\

Sample a random number $r_i$ uniformly at random from $\{0,1,\dots, n-1\}$\;

Send $r_i$ to all players\;

\vspace{2mm}

\textbf{Round 2:}\

Upon receiving $r_j$ from all players, compute
\(
R=\left(\sum_{j=1}^n r_j\right)\bmod n.
\) and send it to all players.

Let $i^*$ be the player whose ID is the $(R+1)$-th smallest ID\;

Player $i^*$ becomes the auctioneer\;

\If {$i\neq i^*$} {send valuation $v_i$ to all players\;}

\vspace{2mm}

\textbf{Round 3:}\

\If{$i\neq i^*$}{
    
    \If{$v_i$ is the highest valuation(excluding auctioneer)}{
        
        Pay the second-highest valuation(excluding auctioneer) to the auctioneer $i^*$\;

        Output $1$ and terminate\;
    }
    \Else{

        Output $0$ and terminate\;
    }
}

\vspace{2mm}

\textbf{Round 4:}\

\If {$i=i^*$} {verify the payment from the highest bidder from Round 3\;

Output $0$ if the payment is valid; otherwise output $\bot$\ and terminate;
}

\textbf{Deviation rule:}
In every round, each player checks whether the messages it receives are
consistent with the prescribed protocol. If a player detects any deviation,
such as a missing message, an invalid message, or inconsistent values of
\(R\), it immediately stops executing the protocol and outputs
\(\bot\).

\end{algorithm}
\begin{theorem}\label{thm:GL_leader_election}
When all players follow Algorithm~\ref{alg:leader_election_gl}, the
algorithm terminates with a valid leader election. Moreover, the player
with the highest valuation is elected with probability
\(1-\frac{1}{n}\), while the player with the second-highest valuation is
elected with probability \(\frac{1}{n}\). Consequently, the expected
social welfare is
\(
\left(1-\frac{1}{n}\right)v_{1}
+\frac{1}{n}v_{2}.
\) where $v_{1}$ and $v_{2}$ denote the highest and second-highest valuations, respectively.
The algorithm achieves expected social welfare at least as high as that of Algorithm~\ref{alg:fair_leader_election}.
The prescribed strategy profile constitutes an ex-post Nash equilibrium and is
ex-post individually rational. The algorithm has \(O(n^2)\) messages,
\(O(1)\) rounds, and uses monetary transfers.
\end{theorem}

\begin{proof}
We will prove all the properties in the theorem statement one at a time.

\medskip\noindent
\textbf{Validity:} We first assume that all players follow the algorithm. We prove validity,
analyze the probability with which the players with the highest and
second-highest valuations are selected, and compute the expected social
welfare. We then establish individual rationality and finally show that
the prescribed strategy profile constitutes a Nash equilibrium.

Since the algorithm consists of four rounds, it terminates after
\(O(1)\) rounds. In the first two rounds, all players generate random
values and compute
\(
R=\left(\sum_{j=1}^n r_j\right)\bmod n.
\)
As in Algorithm~\ref{alg:fair_leader_election}, \(R\) is uniformly
distributed over \(\{0,\ldots,n-1\}\). Hence, every player has probability
\(1/n\) of becoming the auctioneer.

The auctioneer does not participate as a bidder. All other players
send their valuations to all players. Among these players, the
player with the highest valuation becomes the leader and pays the
second-highest valuation among the bidders to the auctioneer. The
auctioneer verifies the payment and outputs \(0\), while the winning
bidder outputs \(1\) and the remaining bidders output \(0\). Therefore, when all players follow the protocol,
exactly one player outputs \(1\), and the resulting outcome is a valid
leader election.

\medskip\noindent
\textbf{Social Welfare:} Let the players be indexed in non-increasing order of their valuations, so that \(v_1\geq v_2\geq\cdots\geq v_n.\)
The player with highest valuation \(v_{1}\) fails to
participate as a bidder only when that player is selected as the
auctioneer. Since every player is selected as the auctioneer with
probability \(1/n\), the player with valuation \(v_{1}\) is elected with
probability
\(
1-\frac{1}{n}.
\)
When the player with valuation \(v_{1}\) is the auctioneer, the player
with valuation \(v_{2}\) has the highest valuation among the remaining
bidders and is therefore elected. Hence, the player with valuation
\(v_{2}\) is elected with probability \(\frac{1}{n}\).
Thus, the expected social welfare is
\(
\mathbb{E}[W_{\mathrm{GL}}]
=
\left(1-\frac{1}{n}\right)v_{1}
+\frac{1}{n}v_{2}
\). And as
\(
\left(1-\frac{1}{n}\right)v_{1}
+\frac{1}{n}v_{2}
\geq
\frac{1}{n}\sum_{i=1}^{n}v_i
\), the expected social welfare of the algorithm is at least the average valuation of the players, i.e. the expected social welfare \(
\mathbb{E}[W_{\mathrm{rand}}]\) of Algorithm~\ref{alg:fair_leader_election}.

\medskip\noindent
\textbf{Ex-post Individual rationality:}
Consider any player \(i\). If \(i\) is not elected, they receive no allocation and make no payment, so their payoff is \(0\). If \(i\) is elected, they receive valuation \(v_i\) and pay the second-highest valuation among the players, excluding the auctioneer. Since the elected player has the highest valuation, this payment is at most \(v_i\), so their payoff is non-negative.

The auctioneer receives the payment made by the elected player, which is the second-highest valuation among the players and is therefore non-negative. Hence, for every valuation profile, all players and the auctioneer receive non-negative payoffs when the prescribed strategy is followed. The mechanism is ex-post individually rational.

\medskip\noindent
\textbf{Ex-post Nash equilibrium:}
We now show that no player can increase its expected utility by
unilaterally deviating from the prescribed strategy, assuming that all
other players follow Algorithm~\ref{alg:leader_election_gl}. Consider an
arbitrary player \(i\). Again we classify possible deviations into three types and show that none of them is profitable.
\begin{itemize}
\item{Case 1: (The deviation is detected)}
Suppose that player $i$ deviates in a way that can be detected by another player. This includes failing to send a required message, sending an invalid random value, sending different values of $r_i$ to different players, or, if $i$ is the winning bidder, failing to make the prescribed payment. The first three types of deviations have already been shown to be unprofitable in Theorem~\ref{thm:fair_leader_election}. In the last case, the auctioneer can verify whether the winning bidder has made the prescribed payment and detect any deviation. Upon detecting such a deviation, the auctioneer outputs $\bot$. Hence, the execution is aborted and, by the utility function in Equation~(\ref{eq:le_utility_function}), player $i$ receives utility $0$. Since following the prescribed strategy gives player $i$ at least \(0\) utility, deviation cannot be a profitable deviation.

\item {Case 2: (The deviation is not detected)}
There can be three types of deviations that are not detected.

\emph{(i) Deviation in the randomization.}
As argued in Theorem~\ref{thm:fair_leader_election}, this deviation doesn't increase or decrease the probability of \(i\) becoming an auctioneer.

\emph{(ii) Deviation in the reported valuation.}
Suppose that player \(i\) is not the auctioneer and reports
\(b_i\neq v_i\) instead of its true valuation. Conditional on \(i\)
being a bidder, the allocation and payment are determined by a
second-price auction. Let \(p_i\) be the highest valuation reported by
the other bidders.

If \(i\) reports \(b_i>p_i\), it wins and pays \(p_i\), obtaining utility
\(v_i-p_i.\)
If \(i\) reports \(b_i<p_i\), it loses and obtains utility \(0\).

If \(v_i>p_i\), truthful reporting makes \(i\) win and gives utility
\(v_i-p_i>0\), whereas any report that makes it lose gives utility \(0\).
If \(v_i<p_i\), truthful reporting makes \(i\) lose and gives utility
\(0\), whereas any report that makes it win gives utility
\(v_i-p_i<0\). If \(v_i=p_i\), both winning and losing give utility \(0\).

Thus, for every possible report \(b_i\),
\(u_i(v_i)\geq u_i(b_i).\)
Hence, truthful reporting is a best response whenever \(i\) is a bidder,
and misreporting its valuation cannot increase its expected utility.

\emph{(iii) Deviation by sending different valuations to different players}

Since payments depend on the valuations reported to the auctioneer, we have shown that overreporting or underreporting those valuations does not improve a node's expected utility. A node could nevertheless report its true valuation to the auctioneer while sending different valuations to other players. This deviation is also unprofitable.

The deviating node can benefit only if its report to the auctioneer makes it the winner. If it does not win according to the valuations reported to the auctioneer, any inconsistency in the payments is detectable, and the auctioneer outputs \(\bot\); thus, the deviation provides no benefit. If the node does win, overreporting to the players does not change its payment, which remains the second-highest bid received by the auctioneer. Underreporting to those players also does not help: the deviating node must still pay the second-highest bid, and another node may mistakenly believe it won and make a payment. The auctioneer detects the inconsistent reports and outputs \(\bot\), so this deviation provides no benefit either.

\item {Case 3: (Deviation in the final output)}
Finally, consider a deviation in the final output. If a player that is
not the designated winner outputs \(1\), the resulting outcome is
invalid and the player receives utility \(0\). If the designated winner
outputs \(0\) instead of \(1\), it gives up the utility associated with
being the leader and therefore cannot increase its payoff.

Similarly, if the auctioneer changes its prescribed output, it cannot
increase its utility. Outputting \(1\) would make the leader-election
outcome invalid, while outputting \(0\) is already its prescribed
behavior.
\end{itemize}
As in Theorem~\ref{thm:fair_leader_election}, so far, we have considered a player's first deviation. A player may, however, deviate multiple times across different rounds. Our analysis covers this possibility because, after any deviation, it shows that the player's expected utility cannot increase, regardless of the player's subsequent actions—including whether it follows the algorithm or deviates again. Thus, regardless of how many times a player deviates, as long as all other players follow the algorithm, no unilateral deviation yields a higher expected utility than following Algorithm~\ref{alg:leader_election_gl}. Therefore, the strategy profile induced by Algorithm~\ref{alg:leader_election_gl} constitutes a Nash equilibrium.
This completes the proof.
\end{proof} 
\section{Algorithms for Team Formation}
\label{sec:teamFormation}
We now generalize the leader election problem to a team formation game, where the objective is to select a constant number \(L\) of players. Observe that leader election is a special case of the team formation problem with \(L=1\). We formalize the exact model below.
We consider the same distributed model as in the above leader election problem, with a different interpretation of the outputs and utility function. The objective is to select a team of exactly \(L\) players. At the end of the protocol, each player outputs a value in \(\{0,1,\bot\}\), where \(1\) indicates that the player is selected in the team, \(0\) indicates that the player is not selected, and \(\bot\) indicates that the player aborts the protocol.

\medskip\noindent
\textbf{Utility Function}
A team formation outcome is \emph{valid} if and only if exactly $L$ players output $1$, and all remaining players output $0$. All other outcomes are considered \emph{invalid}. Let $v_i$ denote the private valuation of player $i$. Player $i$ obtains utility $v_i$ if it is selected in a valid team and $0$ otherwise. In round $r$, let $p_{ik}^r$ denote the net monetary transfer from player $i$ to player $k$, where $p_{ik}^r>0$ means that $i$ pays $k$, and $p_{ik}^r<0$ means that $i$ receives money from $k$. Formally, the utility function of player $i$ is defined as $u_i : \{0,1,\bot\}^n \times \mathbb{R}^{n(n-1)R} \rightarrow \mathbb{R}$, where $R$ is the number of rounds. Let $\mathbf{x}=(x_1,\ldots,x_n)$ denote the outcome vector. Then,
\begin{align}
u_i(\mathbf{x},\mathbf{p}) =
\begin{cases}
v_i-\displaystyle\sum_{r}\sum_{k\neq i}p_{ik}^r,
& \text{if } \mathbf{x}\in\{0,1\}^n,\ x_i=1
\text{ and } \displaystyle\sum_{j=1}^{n}\mathbf{1}[x_j=1]=L,\\[6pt]
-\displaystyle\sum_{r}\sum_{k\neq i}p_{ik}^r,
& \text{otherwise.}
\end{cases}
\label{eq:utility_function_team}
\end{align}

\subsection{Protocols for Team Formation}

We begin with a simple protocol that constitutes a Nash equilibrium and is individually rational: uniformly random team formation. There are \(\binom{n}{L}\) possible teams of size \(L\). All players
agree on a common lexicographic ordering of these teams

\begin{algorithm}[th]
\caption{Random Team Formation}
\label{alg:rand_team}

\textbf{Round 1:}\

Each player \(i\) samples \(r_i\) uniformly at random from
\(\{0,1,\ldots,\binom{n}{L}-1\}\)\;

send \(r_i\) to all players\;

\textbf{Round 2:}\

Upon receiving \(r_j\) from all players, compute
\(R=\left(\sum_{j=1}^{n}r_j\right)\bmod \binom{n}{L}\) and send it to all players.

\textbf{Round 3:}\

Let \(S\) be the \((R+1)\)-th team in the agreed lexicographic ordering\;

If \( i\in S \) output \(1\), else output \(0\).\\
\textbf{Deviation rule:}
In every round, each player checks whether the messages it receives are
consistent with the prescribed protocol. If a player detects any deviation,
such as a missing message, an invalid message, or inconsistent values of
\(R\), it immediately stops executing the protocol and outputs
\(\bot\).
\end{algorithm}
\begin{theorem}\label{thm:fair_team_formation}
When all players follow Algorithm~\ref{alg:rand_team}, the algorithm
terminates with a valid team of size \(L\). Moreover, it is ex-post individually
rational and induces ex-post Nash equilibrium, requires no
monetary transfers, and achieves an expected social welfare equal to the
average social welfare over all valid teams.
\end{theorem}

\begin{proof}
We will prove all the properties in the theorem statement one at a time.

\medskip\noindent
\textbf{Validity:} Using similar argument as in Theorem~\ref{thm:fair_leader_election}, when all players follow the
protocol, the algorithm selects a team uniformly at random from all
teams of size \(L\) uniquely, so its a valid team.

\medskip\noindent
\textbf{Social Welfare:}
Let \(W(T)=\sum_{i\in T}v_i\) denote the social welfare of a team \(T\).
Since every player belongs to a uniformly selected team with probability
\(\frac{L}{n},\)
the expected social welfare is
\[
\mathbb{E}[W_{\text{rand}}] = \sum_{i=1}^{n} v_i \Pr[i\text{ is selected}] = \sum_{i=1}^{n} v_i\frac{L}{n} = \frac{L}{n}\sum_{i=1}^{n} v_i.
\]

\medskip\noindent
\textbf{Ex-post Individual rationality:}
The mechanism involves no monetary transfers. Each player receives
utility \(v_i>0\) if it is selected and \(0\) otherwise. Hence, every player receives a non-negative payoff for every valuation profile when the prescribed algorithm is followed. Therefore, the mechanism is ex-post individually rational.

\medskip\noindent
\textbf{Ex-post Nash equilibrium:}
The Nash equilibrium argument is analogous to that in
Theorem~\ref{thm:fair_leader_election}. In particular, we classify deviations as detectable deviations, undetectable deviations, and deviations in the
final output. A detectable deviation by any player \(i\) results in the detecting player outputting \(\bot\). An abort does not increase the utility of the auctioneer or any player, so no player has an incentive to make a detectable deviation. While an undetectable deviation cannot increase a
player's probability of being selected, since the selected team is
uniformly random and independent of the player's valuation. Finally,
deviating in the final output cannot increase a player's utility, since
an invalid output results in zero utility and a selected player already
receives its full valuation. Our analysis also covers multiple deviations by a player across different rounds because, after any deviation, it shows that the player's expected utility cannot increase, regardless of the player's subsequent actions—including whether it follows the algorithm or deviates again. Thus, regardless of how many times a player deviates, as long as all other players follow the algorithm, no unilateral deviation yields a higher expected utility than following Algorithm~\ref{alg:rand_team}. Thus, no unilateral deviation is
profitable, and the prescribed strategy profile given by Algorithm~\ref{alg:rand_team} constitutes a Nash
equilibrium.
\end{proof}

\subsubsection{Distributed GL-Inspired Mechanism for Team Formation}
Under uniform random team selection, the expected social welfare is
$L/n$ times the sum of all players' valuations. To improve upon this
benchmark, for $1\leq L\leq n-2$, we simulate a Green--Laffont-type
mechanism in the distributed setting. We first select a random player to act as the auctioneer. The selected auctioneer then runs the VCG mechanism and collects the payments made by the selected players. This approach admits two variants. In the first, the auctioneer is excluded from the team, and all \(L\) team members are selected from the other players. In the second, the auctioneer is always included, and the remaining \(L-1\) members are selected from the other players. We describe only the first variant, which excludes the auctioneer, in Algorithm \(\ref{alg:GL-team-formation}\).
\begin{algorithm}[th]
\caption{GL-inspired Mechanism  for Team Formation\label{alg:team_formation_1}}\label{alg:GL-team-formation}
\textbf{Round 1:}
Each player $i$ independently samples
$r_i\in\{0,1,\ldots,n-1\}$ uniformly at random and sends $r_i$ to
every other player.\\
\textbf{Round 2:} All Compute
\(
R=\left(\sum_{i=1}^{n}r_i\right)\bmod m
\)
and send to \(R\) to all the players\;

\textbf{Round 3:} \((R+1)\)-th player in the lexicographic ordering is selected as auctioneer. All remaining players excluding auctioneer send their valuations to all the players\;

\textbf{Round 4:} Among the \(n-1\) non-auctioneer players, The top $L$ players pay the $(L+1)$-th highest valuation to the auctioneer and output \(1\). All other players except the auctioneer output \(0\)\;

\textbf{Round 5:} If all payments are received, the auctioneer outputs \(0\); otherwise it outputs \(\bot\)\;
\textbf{Deviation rule:}
In every round, each player checks whether the messages it receives are
consistent with the prescribed protocol. If a player detects any deviation,
such as a missing message, an invalid message, or inconsistent values of
\(R\), it immediately stops executing the protocol and outputs
\(\bot\) and terminate.
\end{algorithm}

\begin{theorem}\label{thm:team_formation_1}
When all players follow Algorithm~\ref{alg:team_formation_1}, the algorithm
terminates with a valid team of size \(L\). Moreover, the prescribed
strategy profile is ex-post individually rational and constitutes an ex-post Nash
equilibrium, requires \(L\) monetary transfers, and achieves an expected
social welfare at least as high as that of
Algorithm~\ref{alg:rand_team}.
\end{theorem}

\begin{proof}
We will prove all the properties in the theorem statement one at a time.

\medskip\noindent
\textbf{Validity:}
Assume that all players follow Algorithm~\ref{alg:team_formation_1}.
As in the proof of Theorem~\ref{thm:GL_leader_election}, the auctioneer
is selected uniformly at random from the \(n\) players. After the
auctioneer is selected, all other players send their valuations to all the players.
The \(L\) players with the highest valuations among the bidders are
selected and output \(1\), while all remaining players output \(0\).
Thus, exactly \(L\) players output \(1\), and the resulting team is a
valid team of size \(L\).

\medskip\noindent
\textbf{Social Welfare:}
Let the players be indexed in non-increasing order of their valuations,
so that
\(v_1\geq v_2\geq\cdots\geq v_n.\)
Let
\(OPT_L=\sum_{i=1}^{L}v_i\)
denote the maximum possible social welfare of a team of size \(L\).

The auctioneer is selected uniformly at random. If the auctioneer is
not among the top \(L\) valued players, which occurs with probability
\(\frac{n-L}{n},\)
then all top \(L\) players participate in the auction and are selected.
The resulting social welfare is therefore \(OPT_L\).

On the other hand, suppose that the auctioneer is player
\(a\in\{1,\ldots,L\}\). This player cannot participate in the auction.
Consequently, the \(L\) highest-valued bidders are precisely
\(\{1,\ldots,L+1\}\setminus\{a\},\)
and the resulting social welfare is
\(OPT_L-v_a+v_{L+1}.\) Therefore,
\begin{align*}
\mathbb{E}[W_{\mathrm{GL}}] &=\left(1-\frac{L}{n}\right)OPT_L + \frac{1}{n}\sum_{a \in \{1, \dots L\}}\left( OPT_L - v_a +v_{L+1}\right) \\
&= \left(1-\frac{L}{n}\right)OPT_L + \left(\frac{L-1}{n}\right)OPT_L +\frac{L}{n}v_{L+1} \\
&= \left(1-\frac{1}{n}\right)OPT_L +\frac{L}{n}v_{L+1}
\end{align*}
Note that the above quantity is always at least \(\frac{L}{n}\sum_{i=1}^n v_i
=\mathbb{E}[W_{\mathrm{rand}}]\).

\medskip\noindent
\textbf{Ex-post Individual rationality.}
The mechanism is a multi-unit second-price auction with \(L\) identical
positions. Each selected player pays \(L+1)\)-th highest value excluding auctioneer
which is no greater than its own valuation. Thus, every selected player
obtains a non-negative payoff. A player that is not selected makes no
payment and obtains utility \(0\). The auctioneer receives the payments
from the selected players and therefore also obtains a non-negative
payoff. Hence, every player receives a non-negative payoff for every valuation profile when the prescribed algorithm is followed. Therefore, the mechanism is ex-post individually rational.

\medskip\noindent
\textbf{Ex-post Nash equilibrium.}
The equilibrium argument is analogous to that in
Theorem~\ref{thm:GL_leader_election}. A deviation that is detected,
such as failing to send a required message or failing to make a
prescribed payment, causes the detecting player to output \(\bot\), and
the deviating player receives utility \(0\).
So, such a deviation cannot be profitable.

For deviations that are not detected, changing the randomization used
to determine the auctioneer does not change the fact that the
auctioneer is selected uniformly at random, by the same argument used
in Theorem~\ref{thm:fair_leader_election}. Thus, such a deviation cannot
increase a player's expected utility.

Conditional on being a bidder, the allocation of the \(L\) positions and
the corresponding payments form a multi-unit second-price auction.
Truthful reporting is a weakly dominant strategy in this auction:
reporting a value below the true valuation can cause a player to lose a
position that would have given it non-negative utility, while reporting
a value above the true valuation can cause it to obtain a position at a
payment exceeding its true valuation. Hence, no player can increase its
utility by misreporting its valuation.

Finally, deviating in the final output cannot increase a player's
utility. A player that outputs \(1\) without being selected makes the
outcome invalid and receives utility \(0\), while a selected player
already obtains its valuation net of its prescribed payment.

Our analysis also covers multiple deviations by a player across different rounds because after any deviation, it shows that the player's expected utility cannot increase regardless of whether the deviating player follows the algorithm after a deviation. Therefore, no player has a profitable unilateral deviation from the
prescribed strategy. Hence, the strategy profile induced by
Algorithm~\ref{alg:team_formation_1} constitutes a Nash equilibrium.

Since exactly \(L\) selected players make a payment to the auctioneer,
the mechanism uses \(L\) monetary transfers. The protocol terminates in
a constant number of rounds. This completes the proof.
\end{proof} 
\section{Algorithms for Threshold Team Formation}
\label{sec:thresholdTeamFormation}
We now consider the same team formation game, but with an additional constraint. A player derives utility from being selected into the team only if the selected team is sufficiently competent, that is, the sum of the valuations of the selected players is at least a given threshold \(T\). Thus, compared to the plain team formation game, the only change is in the utility function.

\medskip\noindent
\textbf{Utility Function:}
The utility function of player $i$ is defined as
$u_i : \{0,1,\bot\}^n  \to \mathbb{R}$,
where $R$ is the number of rounds. In round $r$, let $p_{ij}^r$ denote the net monetary transfer from player $i$ to player $j$, where $p_{ij}^r>0$ means that $i$ pays $j$, and $p_{ij}^r<0$ means that $i$ receives money from $j$. For an outcome vector $\mathbf{x} = (x_1, \dots, x_n)$,
\begin{align}
u_i(\mathbf{x},\mathbf{p}) =
\begin{cases}
v_i-\displaystyle\sum_{r}\sum_{j\neq i}p_{ij}^r
& \text{if } x_i = 1, \mathbf{x}\in\{0,1\}^n,\ \sum_{j=1}^n \mathbf{1}[x_j = 1] = L,\ \text{and } \sum_{j=1}^n v_j \mathbf{1}[x_j = 1] \ge T,\\[6pt]
-\displaystyle\sum_{r}\sum_{j\neq i}p_{ij}^r
& \text{otherwise.}
\end{cases}
\label{eq:utility_function_TTF}
\end{align}

\subsection{Protocols for Threshold Team Formation}
As before, a simple mechanism satisfying Nash Equilibrium and IR for the threshold team formation problem is to select a feasible team uniformly at random from the set of all feasible teams. The protocol is similar to the team-formation protocol without thresholds.
\begin{algorithm}[th]
\caption{Random Threshold Team Formation (for player $i$)}
\label{alg:rand_t_team}

\textbf{Round 1:}\

Send valuation $v_i$ to all the players\;

Upon receiving all valuations, compute the set $\mathcal{F}$ of feasible teams,
where each team has size $L$ and total valuation at least $T$\;

Order the feasible teams lexicographically according to the IDs of their members and send to all the players\;

Let \(m = |\mathcal{F}|\). If \(m=0\), output \(\bot\) and terminate.\;
\textbf{Round 2:}\
If the feasible-team lists received from the players are not identical, output
\(\bot\) and terminate. Otherwise, sample \(r_i\) uniformly at random from
\(\{0,\ldots,m-1\}\) and send \(r_i\) to all players.
 
\textbf{Round 3:}\

Compute
\(
R=\left(\sum_{i=1}^{n}r_i\right)\bmod m
\)
and send to \(R\) to all the players\;
\textbf{Round 4:}\

$(R+1)$-th team in the lexicographic ordering is selected, If $i$ belongs to the selected team Output $1$, else output \(0\)

\textbf{Deviation rule:}
In every round, each player checks whether the messages it receives are
consistent with the prescribed protocol. If a player detects any deviation,
such as a missing message, an invalid message, or inconsistent values of
\(R\), it immediately stops executing the protocol and outputs
\(\bot\).
\end{algorithm}
\begin{theorem}
When all players follow Algorithm~\ref{alg:rand_t_team}, the algorithm
terminates with a valid team of size $L$ whose total valuation is
is at least $T$, whenever such a team exists. Moreover, the
prescribed strategy profile constitutes an ex-post Nash equilibrium and is
ex-post individually rational, requires no monetary transfers, and achieves an
expected social welfare equal to the average social welfare over all
teams of size $L$ whose total valuation is at least $T$.
\end{theorem}
\begin{proof}
We will prove all the properties in the theorem statement one at a time.

\medskip\noindent
\textbf{Validity:}
Assume that there exists at least one team of size \(L\) whose total
valuation is at least \(T\). When all players follow the protocol,
all players obtain the same set of feasible teams, since every player
broadcasts its true valuation. The random selection procedure chooses
one of these feasible teams uniformly at random. Hence, the algorithm
terminates with a valid team of size \(L\) whose total valuation is
at least \(T\).

\medskip\noindent
\textbf{Social Welfare:}
Let \(\mathcal{F}\) denote the set of all teams of size \(L\) whose total
valuation is at least \(T\), and let \(m=|\mathcal{F}|\). Since the
sum modulo \(m\) of the independently chosen random values is uniformly
distributed over \(\{0,\ldots,m-1\}\), every team in \(\mathcal{F}\) is
selected with probability \(1/m\). Therefore, if
\(W(S)=\sum_{j\in S}v_j\) denotes the social welfare of team \(S\), the
expected social welfare is
\[
\mathbb{E}[W_{\mathrm{rand}}]
=\sum_{S\in\mathcal{F}}\Pr[S\text{ is selected}]W(S)\
=\frac{1}{|\mathcal{F}|}\sum_{S\in\mathcal{F}}W(S).
\]
Thus, the expected social welfare is the average social welfare over
all feasible teams.

\medskip\noindent
\textbf{Ex-post Individual rationality.}
The mechanism involves no monetary transfers. A player receives utility
\(v_i>0\) if it belongs to the selected team and \(0\) otherwise.  Hence, the
mechanism is individually rational.

\medskip\noindent
\textbf{Ex-post Nash equilibrium.}
We now show that no player can increase its expected utility by
unilaterally deviating from the prescribed strategy, assuming that all
other players follow the protocol. Consider an arbitrary player \(i\).

As in Theorem~\ref{thm:fair_leader_election}, deviations that are
detected by another player, such as failing to send a required message
or sending an invalid random value or sending different random values to different players, result in an aborted execution. An abort does not increase the utility of the auctioneer or any player, so no player has an incentive to make a detectable deviation. It remains to consider deviations in the randomization and in the
reported valuation.

\emph{Deviation in the randomization.}
Suppose player \(i\) chooses its random value according to an arbitrary
distribution over \(\{0,\ldots,m-1\}\), while sending the same value to
all players. Since all other players follow the prescribed strategy,
at least one other player's random value is chosen independently and
uniformly. Consequently, the sum of the random values modulo \(m\)
remains uniformly distributed over \(\{0,\ldots,m-1\}\), irrespective of
the distribution used by player \(i\). Hence, every feasible team
continues to be selected with probability \(1/m\), and changing the
distribution of its random value cannot increase player \(i\)'s
expected utility.

\emph{Deviation in the reported valuation.}
We now consider a deviation in which player \(i\) reports
\(b_i\neq v_i\) instead of its true valuation. Let \(P\) denote the
number of feasible teams under the truthful valuation profile, and let
\(C\) denote the number of those feasible teams that contain player
\(i\). Under truthful reporting, player \(i\) is selected with
probability
\(\frac{C}{P}.\)
Whenever \(i\) is selected as part of one of these teams, its true
valuation is realized as utility.

First suppose that player \(i\) overreports its valuation. Any team that
was feasible under the truthful valuation profile remains feasible, so
the \(C\) feasible teams containing \(i\) remain feasible. The
overreport may additionally make \(H\geq 0\) previously infeasible
teams appear feasible according to the reported valuations.

However, any such newly feasible team has total \emph{true} valuation
strictly less than \(T\). Thus, if one of these newly feasible teams is selected,
player \(i\) does not obtain its positive utility, since the threshold
condition is not actually satisfied. Consequently, the probability of
obtaining positive utility is at most
\(\frac{C}{P+H}
\leq
\frac{C}{P}.\)
Therefore, overreporting cannot increase player \(i\)'s expected utility.

Now suppose that player \(i\) underreports its valuation. In this case,
some teams that were feasible under the truthful valuation profile may
become infeasible according to the reported valuations. Since only the
valuation of player \(i\) changes, the only teams that can be removed
from the feasible set are teams containing \(i\). Let \(k\) denote the
number of such teams removed. The probability that \(i\) is selected
then becomes
\(\frac{C-k}{P-k},\)
where \(0\leq k\leq C\). We have
\(
\frac{C-k}{P-k}\leq\frac{C}{P},
\)
because
\((C-k)P\leq C(P-k)\)
is equivalent to
\(k(P-C)\geq0.\)
Thus, underreporting cannot increase the probability that player \(i\)
is selected. Hence, it cannot increase its expected utility. Therefore, truthful reporting maximizes the expected utility of player
\(i\).  Sending different valuations to different players is also unprofitable because it can create inconsistencies among the feasible team lists they send, which causes players who follow the algorithm to output \(\bot\).

Our analysis also covers multiple deviations by a player across different rounds because after any deviation, it shows that the player's expected utility cannot increase regardless of whether the deviating player follows the algorithm after a deviation. Therefore, no player has a profitable unilateral deviation from the
prescribed strategy. Hence, the strategy profile induced by
Algorithm~\ref{alg:rand_t_team} constitutes a Nash equilibrium.

Finally, the protocol uses no monetary transfers and terminates in a
constant number of rounds. This completes the proof.
\end{proof}

\subsubsection{Mechanism: GL-inspired for Threshold Team Formation}
Now that we have a trivial randomized protocol for threshold team formation, the next step is to simulate a Green--Laffont-type mechanism for the same problem, for $1\leq L\leq n-2$-. However, a new difficulty arises in the threshold setting. In order for the total valuation of the selected team to meet the threshold, certain players may be indispensable, i.e., they must belong to every feasible team.

For example, consider \(n=5\), \(L=3\), threshold \(T=9\), and player valuations \((10,2,2,2,1)\). Every feasible team must include player \(1\). Consequently, if player \(1\) is selected as the auctioneer, then no feasible team can be formed among the remaining players.

To address this issue, we modify the mechanism. We assume that there exists at least one feasible team whose total valuation is at least the threshold. Suppose player \(i\) is selected as the auctioneer. The players, other than the auctioneer, broadcast their private valuations. All players first check whether the team consisting of the \(L\) highest-valued players excluding player \(i\) is feasible. If so, the mechanism proceeds exactly as the standard GL-inspired mechanism. Otherwise, player \(i\) is included in the team together with the \(L-1\) highest-valued remaining players. In this case, the auctioneer does not make any payment, and each of the remaining \(L-1\) selected players pays the \(L\)-th highest reported valuation to the auctioneer.
A detailed description of the protocol is given below.\\

\begin{algorithm}[t]
\caption{GL-inspired Threshold Team Formation\label{alg:team_formation_threshold_2}}

\textbf{Round 1:}\

Each player samples a random number \(r_i\) uniformly at random from
\(\{0,\ldots,n-1\}\) and sends it to all players\;

\textbf{Round 2:}\

All players compute
\(
R=\left(\sum_{j=1}^{n}r_j\right)\bmod n,
\)
and send it to all the players, let \(i^*\) be the player with the \((R+1)\)-th smallest ID. Player \(i^*\) becomes the auctioneer\;

If \(i\neq i^*\), send valuation \(v_i\) to all players\;

\textbf{Round 3:}\

Let \(S\) be the set of the \(L\) highest-valued players excluding \(i^*\)\;

\eIf{$\sum_{j\in S}v_j\ge T$}{
    Players in \(S\) pay the \((L+1)\)-th highest valuation to the auctioneer and output \(1\)\;

    All remaining players except the auctioneer output \(0\)\;
}{
    The \(L-1\) highest-valued players excluding \(i^*\) pay the \(L\)-th highest valuation to the auctioneer and output \(1\)\;

    All remaining players except for auctioneer output \(0\)\;
}

\textbf{Round 4:}\

\If{$i=i^*$}{
    Verify that all required payments have been received\;

    \eIf{all payments are valid}{
        Output \(0\) if the auctioneer was excluded in Round 3; otherwise output \(1\)\;
    }{
        Output \(\bot\)\;
    }
}
\textbf{Deviation rule:}
In every round, each player checks whether the messages it receives are
consistent with the prescribed protocol. If a player detects any deviation,
such as a missing message, an invalid message, or inconsistent values of
\(R\), it immediately stops executing the protocol and outputs
\(\bot\).
\end{algorithm}

We assume that at least one feasible team exists. Without this assumption, adding the auctioneer to a team may not result in a feasible team. Asking the auctioneer whether their inclusion would make the team feasible would not resolve the issue: the auctioneer could falsely claim that the threshold is met to collect payments. The selected players would then pay without forming a feasible team, allowing the auctioneer to profit from this deviation. Hence, the mechanism is Nash equilibrium only under the assumption that at least one feasible team exists.\\

\begin{theorem}
Assume that there exists at least one team of size $L$ whose total
valuation is at least $T$. When all players follow
Algorithm~\ref{alg:team_formation_threshold_2}, the algorithm terminates
with a valid team of size $L$ whose total valuation is
at least $T$. Moreover, the prescribed strategy profile constitutes an ex-post Nash equilibrium and is an ex-post individually rational, requires at most L monetary
transfers.
\end{theorem}
\begin{proof}
We will prove all the properties in the theorem statement one at a time.

\medskip\noindent
\textbf{Validity:}
We first consider the case in which all players follow the prescribed
strategy. The selection of the auctioneer is identical to that in
Algorithm~\ref{alg:fair_leader_election}. Hence, \(R\) is uniformly
distributed over \(\{0,\ldots,n-1\}\), and every player is selected as
the auctioneer with probability \(1/n\). Once the auctioneer \(i^*\) is
fixed, all other players broadcast their valuations. If the \(L\)
highest-valued players excluding \(i^*\) have total valuation at least
\(T\), these \(L\) players are selected. Otherwise, the \(L-1\)
highest-valued players excluding \(i^*\), together with \(i^*\), are
selected. Thus, whenever there exists a feasible team of size \(L\),
the algorithm outputs a team of size \(L\) whose total valuation is at
least \(T\).

\medskip\noindent
\textbf{Social Welfare:}
Let \(C\subseteq N\) denote the set of compulsory players, i.e., players that must belong to every feasible team in order to satisfy the threshold constraint. Assume that the players are indexed such that
\(v_1\ge v_2\ge\cdots\ge v_n\).

If the auctioneer \(a\) belongs to \(C\), then \(a\) is forced to be included in the selected team, and hence the mechanism selects an optimal team of size \(L\). Similarly, if \(a>L\), then the auctioneer is not among the top \(L\) players, and the mechanism again selects the optimal team consisting of the top \(L\) players. Thus, a loss in social welfare can occur only when \(a\in\{1,\ldots,L\}\setminus C\). In this case, player \(a\) is excluded and player \(L+1\) is included, yielding welfare \(OPT_L-v_a+v_{L+1}\). Therefore,
\begin{align*}
\mathbb{E}[W_{\mathrm{TGL}}]
&=\left(1-\frac{L}{n}\right)OPT_L +\frac{1}{n}\sum_{a\in C}OPT_L +\frac{1}{n}\sum_{a\in\{1,\ldots,L\}\setminus C} \left(OPT_L-v_a+v_{L+1}\right)\\
&=\left(1-\frac{L}{n}\right)OPT_L +\frac{1}{n}\sum_{a\in\{1,\ldots,L\}}(OPT_L -v_a ) +\frac{1}{n}\sum_{a\in C}v_a +\frac{1}{n}\sum_{a\in\{1,\ldots,L\}\setminus C} v_{L+1}\\
&\ge
\left(1-\frac{L}{n}\right)OPT_L +\frac{L-1}{n}OPT_L +\frac{L}{n}v_{L+1} \qquad (\text{as } v_a \ge v_{L+1} ~~ \forall a \in C)\\
&=
\left(1-\frac{1}{n}\right)OPT_L +\frac{L}{n}v_{L+1}
\end{align*}

\medskip\noindent
\textbf{Ex-post Individual rationality:}
We show that following the protocol gives every player a
non-negative payoff, when all the other players following the protocol.
If player \(i\) is not selected, it makes no payment and receives payoff
\(0\). If player \(i\) is selected, there are two possibilities. In the
first branch, each selected player pays the \((L+1)\)-st highest
valuation. Since a selected player is among the \(L\) highest-valued
players, its valuation is at least the payment it makes. Hence, its
payoff is non-negative. In the second branch, each selected
non-auctioneer player pays the \(L\)-th highest valuation. Again, every
selected player has valuation at least this payment, and therefore its
payoff is non-negative. The auctioneer makes no payment and receives
its valuation whenever it is selected. Thus, every player who follows
the prescribed strategy obtains a non-negative final payoff. Therefore,
Algorithm~\ref{alg:team_formation_threshold_2} is individually rational.

\medskip\noindent
\textbf{Ex-post Nash equilibrium:}
We now prove that the prescribed strategy profile constitutes a Nash
equilibrium. Consider an arbitrary player \(i\), and assume that all
other players follow the prescribed strategy.

A deviation in the generation or transmission of the random value
cannot increase the probability that \(i\) becomes the auctioneer. In
particular, if \(i\) uses any distribution over
\(\{0,\ldots,n-1\}\) while sending the same value to all players, the
random value generated by at least one other player makes \(R\) uniform,
as shown in Theorem~\ref{thm:fair_leader_election}. Hence, \(i\) is still
the auctioneer with probability \(1/n\). If \(i\) sends different random
values to different players, different players may compute different
values of \(R\). This deviation is detected by the deviation rule when the players broadcast \(R\) and
causes the corresponding players to output \(\bot\), so it cannot be
profitable.

It therefore remains to consider deviations after the auctioneer
\(i^*\) has been determined. We distinguish whether the auctioneer is
compulsory.
\begin{itemize}
\item \textbf{Case 1: The auctioneer is not compulsory.}

Since $i^*$ is not compulsory, there exists a feasible team of size $L$
that excludes $i^*$. Under truthful reports, let $S$ be the $L$ highest-valued
players other than $i^*$. Since a feasible team excluding $i^*$ exists,
the sum of the valuations in $S$ is at least $T$, and the mechanism selects
$S$.
First consider the auctioneer $i^*$. Its valuation is not used to determine
the selected team, so changing its report does not affect the outcome or its
utility. Thus, the auctioneer has no profitable valuation deviation.
Now consider a player $i\in S$. Let
\(
h_S=\max_{j\notin S\cup\{i^{*}\}}v_j,
\)
the highest valuation among the players outside $S\cup\{i^*\}$. Under
truthful reporting, player $i$ is selected and pays $h_S$, so its utility is
$v_i-h_S\geq 0$. If $i$ changes its report but remains selected in the same team, its payment
does not decrease, so the deviation cannot increase its utility. If the
deviation changes the selected team, then either $i$ is not selected, giving
it utility $0$, or it is selected under the threshold-failure branch. In the
latter case, its payment is at least $h_S$, so its utility is at most
$v_i-h_S$. Hence, no deviation gives $i$ a higher utility than truthful
reporting.

Finally, consider a player $i\notin S\cup\{i^{*}\}$. Truthful reporting gives
this player utility $0$. Any deviation that causes $i$ to be selected
requires it to pay at least $h_S$. Since $v_i\leq h_S$, its utility from
being selected is at most $v_i-h_S\leq 0$. A deviation that leaves $i$
unselected also gives utility $0$. Therefore, no deviation is profitable.

Thus, when the auctioneer is not compulsory, truthful reporting is a best
response for every player.

\item \textbf{Case 2: The auctioneer is compulsory.}

Suppose $i^*$ is compulsory. By definition, every feasible team of size
$L$ must contain $i^*$. Therefore, the $L$ highest-valued players other
than $i^*$ have total valuation less than $T$. The mechanism consequently
selects the $L-1$ highest-valued players other than $i^*$, together with
the auctioneer $i^*$.
First consider the auctioneer $i^*$. Its valuation does not affect which
other $L-1$ players are selected, and it makes no payment. Thus, misreporting
its valuation cannot increase its utility. Deviating from its prescribed
final output can only make the outcome invalid or cause it to lose the
utility it receives from being selected. Hence, the auctioneer has no
profitable deviation.
Now consider a player $i$ among the $L-1$ selected players. Let $h_S$ be
the $L$-th highest valuation among the players other than $i^*$. Under
truthful reporting, $i$ is selected and pays $h_S$, so its utility is
$v_i-h_S\geq 0$. If $i$ underreports but remains selected, its payment
remains $h_S$. If it underreports enough to become unselected, it loses
the utility from selection. Thus, underreporting cannot increase its
utility.
If $i$ overreports without causing the mechanism to exclude $i^*$, the
selected team and $i$'s payment remain unchanged, so its utility does not
increase. If the overreport causes the mechanism to enter the branch that
selects $L$ players other than $i^*$, the resulting team is infeasible
under the true valuations. Since $i^*$ is compulsory, every size-$L$
team excluding $i^*$ has total true valuation less than $T$. Therefore,
$i$ receives no utility from being selected in that team. Hence,
overreporting is not profitable.
Finally, consider a player $i$ who is not among the $L-1$ selected players.
Truthful reporting gives it utility $0$. Underreporting cannot make it
selected. If it overreports without causing the mechanism to exclude
$i^*$, it remains unselected and its utility does not increase. If the
overreport causes the mechanism to select $L$ players other than $i^*$,
that team is infeasible under the true valuations, so $i$ receives no
utility from being selected. Thus, no deviation is profitable.
Therefore, when the auctioneer is compulsory, truthful reporting is a
best response for every player.
\end{itemize}
In both cases, sending different valuations to different players is also unprofitable, by an argument similar to that in Case 2 of Theorem~\ref{thm:GL_leader_election}. Finally, our analysis also covers multiple deviations by a player across different rounds because after any deviation, it shows that the player's expected utility cannot increase regardless of whether the deviating player follows the algorithm after a deviation. Therefore, no player has a profitable unilateral deviation from the
prescribed strategy. Hence, the strategy profile induced by
Algorithm~\ref{alg:team_formation_threshold_2} constitutes a Nash
equilibrium. This completes the proof.
\end{proof}

\noindent
One might expect the GL-inspired protocol to always achieve higher expected
social welfare than the uniformly randomized mechanism. However, neither
mechanism always performs better than the other. We illustrate this with two
instances.

\medskip
\noindent
\textbf{Instance 1: The uniformly randomized mechanism achieves higher
expected social welfare.}

Consider five players \(1,2,3,4,5\) with valuations
\(
(v_1,v_2,v_3,v_4,v_5)=(1,2,2,2,10),
\)
and let \(L=3\) and \(T=6\). The feasible teams are
\[
\{1,2,5\},\quad
\{1,3,5\},\quad
\{1,4,5\},\quad
\{2,3,4\},\quad
\{2,3,5\},\quad
\{2,4,5\},\quad
\{3,4,5\}.
\]
Their respective welfare values are
\(
13,13, 13,6, 14, 14, 14.
\)
Thus, under uniform random formation of a feasible team,
\(
\mathbb{E}[W_{\mathrm{rand}}]
=
\frac{13+13+13+6+14+14+14}{7}
=
\frac{87}{7}
\approx 12.4286.
\)

Under the GL-inspired mechanism, the selected team has valuations
\((10,2,2)\) when player \(1\) or any player with valuation \(2\) is selected
as the auctioneer, and valuations \((2,2,2)\) when the player with valuation
\(10\) is selected as the auctioneer. Therefore,
\(
\mathbb{E}[W_{\mathrm{GL}}]
=
\frac{4}{5}\cdot 14+\frac{1}{5}\cdot 6
=
12.4.
\)
Hence, in this instance,
\(
\mathbb{E}[W_{\mathrm{GL}}]<
\mathbb{E}[W_{\mathrm{rand}}].
\)

\medskip
\noindent
\textbf{Instance 2: The GL-inspired mechanism achieves higher expected
social welfare.}

Keep the same valuations and let \(T\le 5\). Then every team of size \(3\)
is feasible. The ten teams have total welfare
\(
3\cdot 5+3\cdot 13+6+3\cdot 14=102.
\)
Therefore, under uniform random formation of a feasible team,
\(
\mathbb{E}[W_{\mathrm{rand}}]
=
\frac{102}{10}
=
10.2.
\)
The expected welfare of the GL-inspired mechanism remains
\(
\mathbb{E}[W_{\mathrm{GL}}]=12.4.
\)
Thus, in this instance,
\(
\mathbb{E}[W_{\mathrm{GL}}]
>
\mathbb{E}[W_{\mathrm{rand}}].
\)

These two instances show that neither mechanism uniformly dominates the
other in expected social welfare.

\section{Future Work}
\label{sec:futureWork}
For the Leader Election and Team Formation problems, our GL-inspired protocols achieve expected social welfare at least as high as that of the corresponding uniformly random protocols. It remains an open question whether there exist mechanisms that can provide strictly better welfare guarantees, or whether the guarantees achieved by our protocols are optimal. Establishing such upper bounds or designing mechanisms that improve upon our protocols is an interesting direction for future work.
For the Threshold Team Formation problem, we presented two protocols. Neither protocol uniformly dominates the other in expected social welfare. In some instances, the GL-inspired mechanism achieves higher expected welfare, while in others, uniformly random feasible-team selection performs better. An interesting direction for future work is to characterize the instances in which each mechanism is preferable. Another natural direction is to design new mechanisms that consistently outperform both approaches.

Conditional on a valid feasible allocation, a player's gross value depends only on its own membership; our model does not distinguish among feasible teams containing that player. A richer preference model would allow players to distinguish among feasible teams. For example, a player may first prefer being selected and, among all teams containing it, prefer teams with higher total valuation. Understanding how such preferences affect the design of truthful distributed mechanisms remains an interesting open problem.

we introduced monetary transfers into the \textsc{Congested Clique} model, where any player can directly transfer payments to any other player. Extending this framework to general network topologies, where payments may need to be routed through intermediate nodes, and studying mechanism design problems in such settings constitutes another promising direction for future research.

Finally, another direction is to relax the assumption that the team size is constant. In particular, it would be interesting to design mechanisms that can select teams of non-constant size while satisfying the threshold constraint and achieving high average valuation, thereby balancing the size of the selected team with the quality of its members.

\section{Conclusion}
\label{sec:conclusion}
We extend the \textsc{Congested Clique} model by allowing monetary transfers between neighboring nodes, thereby enabling mechanism-design considerations in distributed networks without requiring a trusted third party. Within this model, we formulate leader election and team formation as games among rational agents and design protocols for these problems on clique networks. Our protocols produce valid outcomes when all agents follow the prescribed strategies, are ex-post individually rational, constitute ex-post Nash equilibria, and terminate in \(O(1)\) rounds.

Although the underlying second-price auction mechanisms provide stronger incentive guarantees, namely dominant-strategy incentive compatibility (DSIC), we do not claim DSIC for our distributed mechanisms. In the distributed setting, monetary transfers cannot be enforced by a central authority: agents can only verify whether the prescribed payments have been made and react to deviations. Moreover, the correctness of some of our protocols relies on designated auctioneers performing their prescribed verification and termination steps. We show that auctioneers have no incentive to deviate from these steps; however, this establishes that following the prescribed strategy is a best response when other agents follow their prescribed strategies, which is sufficient for an ex-post Nash equilibrium but does not establish dominant-strategy incentive compatibility. This distinction highlights an important challenge in translating classical mechanism-design guarantees to distributed environments with strategic agents and no trusted third party.

\end{document}